# Energy-efficient 3D composite manufacturing through localized Joule heating and tension-driven structuring

Nahid Tushar,[1] Youwen Liang,[1] Kaiyue Deng,[2] Kun (Kelvin) Fu,[2] Wan Shou[1,3*]
[1]Department of Mechanical Engineering, University of Arkansas, AR 72701, USA
[2]Department of Mechanical Engineering, University of Delaware, DE 19716, USA
[3]Arkansas Materials Institute, Fayetteville, AR 72701, USA
*Correspondence: wshou@uark.edu

## Abstract

Continuous carbon fiber-reinforced thermoset composites are essential for lighweight structures in aerospace, transportation, robotics, and energy systems. However, their manufacturing remains constrained by tooling-intensive shaping and energy-intensive bulk thermal curing. Furthermore, their dimension and geometry are often limited due to the part-specific molds and the size of ovens or autoclaves for curing. Here, we report a continuous carbon fiber-enabled localized Joule heating and tension-driven structuring strategy for 3D thermoset composite manufacturing. Specifically, carbon fiber is used as an internal resistive heating source for in-situ curing of epoxy, while pre-designed contact points are utilized to define the structure through tension. By generating and locking heat directly within the structured fibers, our process delivers thermal energy effectively to the reactive resin, which enables energy-efficient, oven-free, 3D composite manufacturing. With proper engineering of contacts and processing parameters, a variety of structures are demonstrated, including planar frames, out-of-plane structures, and thin-wall structures, with simultaneous whole-part curing. We also show that the Joule heating strategy is capable of joining structures to create complex frame and lattice structures. Together, these results establish a new manufacturing route for continuous carbon fiber-reinforced thermoset composites, opening opportunities for scalable fabrication, in-situ repair, and joining of advanced composite structures.

## Main Text

Carbon fiber-reinforced thermoset composites (CFRTCs) are widely used in aerospace, automotive, defense, and energy systems due to their excellent mechanical properties and thermal stability, as well as their lightweight[1–4]. However, conventional CFRTC manufacturing typically relies on part-specific tooling and molds together with thermal curing in ovens or autoclaves, resulting in long processing cycles, substantial energy demand, and constraints on attainable geometry and structural scale[2,5,6]. These limitations have motivated growing interest in additive manufacturing (AM) as an alternative route for continuous-fiber composite fabrication with increased geometric flexibility and potentially reduced processing energy[7–11]. Recently, various strategies have been reported for CFRTC printing, including frontal polymerization[12–15], in situ heating with a heater[16–18], or laser[5], or dielectric barrier discharge-assisted Joule heating[19]. Alternatively, UV curable thermoset (namely, photopolymers) are used for CFRTC 3D printing[20]; however, the drawbacks of photocurable resins are attributed to the low penetration depth of the activation light, and instability of photopolymer, resulting in lower-performance CFRTC[20–24]. Other approaches, such as filament winding with a cylinder support[16], and tethering with structured 3D support[25,26], provide alternative routes for producing continuous-fiber architectures. Generally, these printing or manufacturing methods co-extrude fiber-resin and cure the resin locally in a section-by-section style, or pre-fabricate 3D structure and post-cure with oven. Yet, a great amount of thermal energy is wasted during curing through either energy conversion or heat conduction/radiation. Furthermore, continuous-fiber reinforced thermoset composite printing remains challenging due to the requirements of simultaneous control of resin impregnation, fiber placement, consolidation, and shape retention during fabrication[27].

To address the energy-efficient limitation, Joule heating provides a particularly attractive route for localized thermoset curing because the intrinsic electrical conductivity of CF allows heat to be generated directly within the reinforcement rather than transferred from an external thermal environment[28–31]. Localized electrical heating can therefore concentrate thermal energy within the material being processed while avoiding the need to heat a large surrounding oven or autoclave volume and cutting thermal losses and overall energy consumption[32]. However, Joule heating alone provides a curing mechanism rather than a means of constructing the composite geometry. Formation of 3D continuous-fiber structures still requires controlled fiber routing, support, consolidation, and shape retention. Therefore, integrating oven-free electrical curing with a strategy simultaneously manipulating and stabilizing continuous CF into 2D and 3D architectures remains a kay manufacturing challenge. More broadly, current AM approaches remain limited in throughput, achievable part size, interlayer bonding, and energy efficiency[33–35].

Here, we report continuous carbon fiber-enabled localized Joule heating and tension-driven structuring of thermoset (FLASH) for 3D carbon fiber-reinforced thermoset composite (CFRTC) manufacturing. In FLASH, impregnated CF is routed under tension around engineered contact points to define the intended geometry, while the electrical conductivity of the CF enables it to act simultaneously as an internal resistive heating element and, after curing, as the structural reinforcement. This integration enables oven-free in-situ curing while reducing reliance on conventional part-specific molds. We characterize how active heated length, tow size, and resin impregnation influence the electrothermal response, establish temperature-controlled curing conditions, and validate the resulting cure state using thermal analysis. Energy measurements further quantify how specific energy consumption scales with tow size and processing length. Finally, FLASH is demonstrated across planar, out-of-plane, multi-pass, frame-like, shell-like, and interconnected composite architectures, including meter-scale and functional lightweight structures. Together, these results establish FLASH as an oven-free manufacturing strategy that couples continuous-fiber structuring and localized curing toward scalable and geometrically adaptable thermoset composite fabrication.

## Tension-driven composite structuring

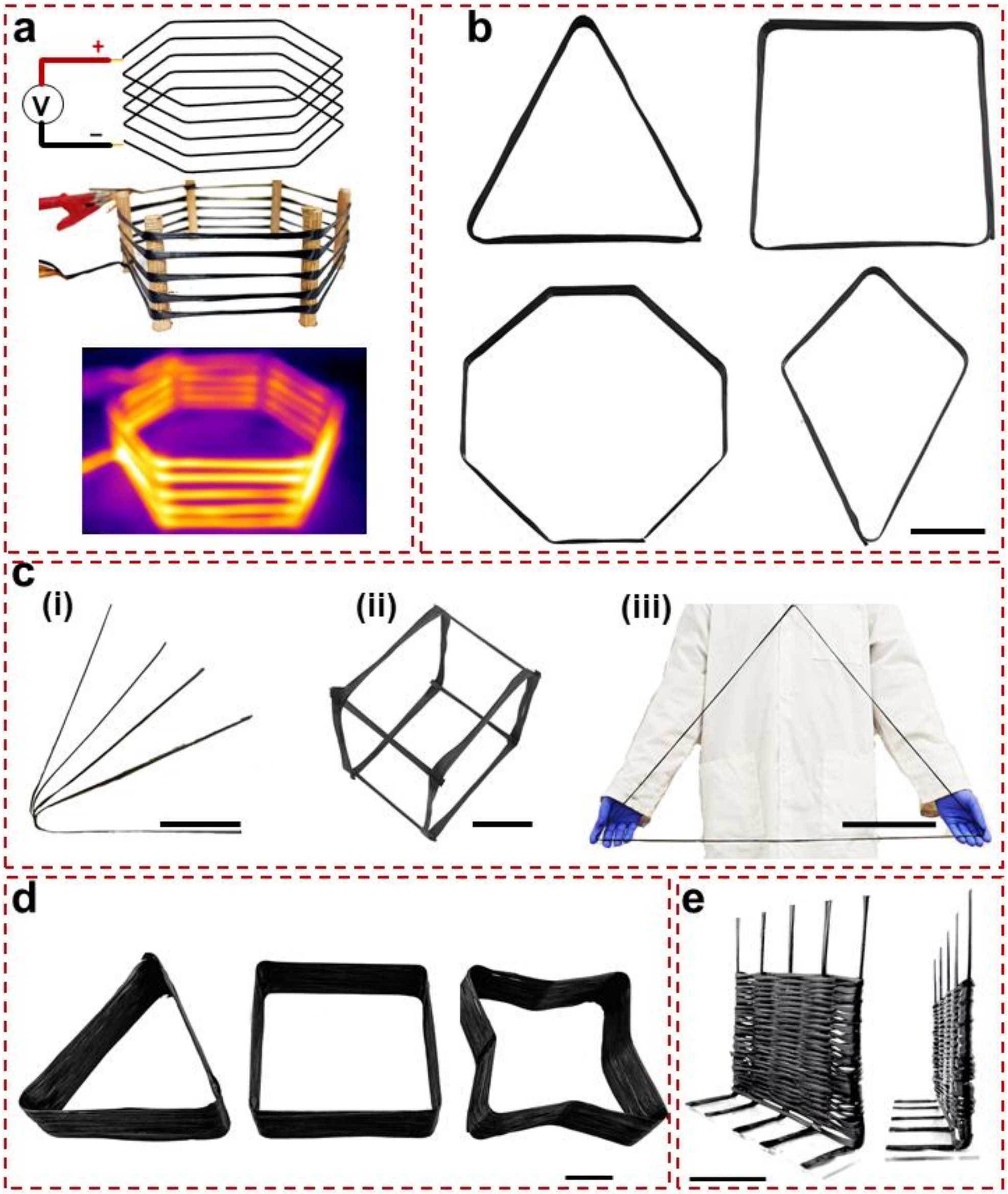

**Fig. 1 | Localized Joule heating-enabled 3D continuous carbon fiber reinforced thermoset composite manufacturing. a,** Schematic illustration of FLASH for a representative multilayer hexagonal structure and its corresponding infrared image. **b,** Examples of planar closed-loop composite geometries fabricated by FLASH, including triangular, square, hexagonal, and diamond-shaped structures. **c,** Demonstrations of freeform and out-of-plane fabrication: (i) bent composite with different angles, (ii) 3D cubic frame structure, and (iii) a meter-scale freestanding triangular structure. **d,** Multi-pass deposition of thicker composite members in triangular, square, and curved closed-loop forms, illustrating the ability to build structural sections through repeated placement and curing. **e,** Interwoven wall-like architecture demonstrating extension of the method toward multidirectional and textile-inspired reinforcement layout. **Scale bars:** 2 cm in **b, c(i), c(ii), d,** and **e;** 20 cm in **c(iii).**

As shown in Fig. 1a, we leverage tension in the continuous carbon fiber (CF) between engineered contact points and the placement head to route impregnated CF tow into a prescribed geometry[36–39]. When a voltage is applied across the electrically connected CF pathway, resistive heating is generated directly within the fiber, enabling in-situ curing of the whole structure. The CF therefore serves simultaneously as the structural reinforcement and the internal resistive heating element. As curing proceeds, crosslinking of the resin stabilizes the tension-defined geometry. Representative infrared imaging in Fig. 1a and Supplementary Fig. 1 shows localized heating along the electrically connected fiber pathway.

Using this approach, planar triangular, square, hexagonal, and diamond-shaped structures are fabricated through tension-driven placement followed by localized Joule heating (Fig. 1b). We further demonstrate out-of-plane structures, such as bent structures with different angles (Fig 1c-i and Supplementary Fig. 2). Robotic manipulation can be incorporated to automate continuous-fiber placement and tension control, as illustrated by the integrated system in Supplementary Fig. 3[37]. A cubic frame is fabricated through sequential FLASH processing and additive joining of Joule-cured composite members (Fig. 1c-ii and Supplementary Fig. 4). To examine dimensional scalability, a meter-scale freestanding triangular structure is also fabricated (Fig. 1c-iii), demonstrating that tension-guided structuring and localized curing can be extended beyond small laboratory-scale geometries.

FLASH is also used to produce thicker structural sections through repeated fiber placement. Multi-pass triangular, rectangular, and concave shell-like structures are fabricated using support pillars positioned at prescribed locations together with robotic or rotary-assisted fiber placement (Fig. 1d and Supplementary Fig. 5). Unlike conventional filament winding, in which the attainable geometry is strongly governed by the supporting mandrel, tension-guided manipulation can accommodate concave paths and other geometries that are difficult to realize by conventional winding alone[1]. In addition to temporary support pillars, previously fabricated composite members or sections cut from commercial composite panels or tubes can be used as contact and routing features for subsequent fiber placement (Supplementary Fig. 6).

Because electrical heating is generated within the continuous CF pathway, curing can occur along an extended electrically connected structure rather than being restricted to a locally heated deposition zone. For the demonstrated small-scale structures, this enables near-simultaneous curing of multiple connected regions and provides a route toward whole-structure curing without an oven. Such an approach may help reduce some of the interlayer limitations associated with sequential layer-by-layer curing in continuous-fiber additive manufacturing[8]. A semi-automated interwoven wall architecture is further demonstrated by first fabricating vertical composite members and subsequently routing continuous CF between them before a second Joule-curing step (Fig. 1e). This textile-inspired configuration illustrates how robotic manipulation and localized electrical curing can be extended toward multidirectional reinforcement architectures.

Together, these demonstrations establish the central manufacturing principle of FLASH: the continuous CF pathway is used to carry tension during shape formation, conduct electrical current for localized heat generation, and provide reinforcement after curing. By coupling these functions within the same material pathway, FLASH links composite structuring and thermal processing without relying on conventional part-specific molds or bulk oven curing.

## Control of Joule heating for curing

To understand how localized Joule heating governs processability and curing, we characterized the thermal response of dry and impregnated CF tows under direct-current (DC) excitation, with electrical power calculated from the measured voltage and current. For dry 12K CF tows (with 12,000 filaments), the steady-state midpoint temperature increased monotonically with measured electrical power, while shorter active heated lengths reached higher temperatures at comparable power (Fig. 2a). This length dependence is represented using a reduced steady-state heat-balance model in which electrical input is balanced by length-dependent heat-loss terms, a length-independent end/contact-loss contribution, and a nonlinear radiation-like contribution, as described in Methods. The fitted response shows that the attainable steady-state temperature depends on both electrical input and active heated length. The inset of Fig. 2a shows the corresponding current-voltage behavior used to determine measured electrical input power. Because the effective electrical resistance varies with operating condition, voltage and current are treated as coupled measured quantities rather than independent process-control variables. These measurements establish the electrical and geometric dependence of the thermal response, while temperature-controlled FLASH curing subsequently uses closed-loop feedback to regulate the delivered electrical input.

We next examined the influence of tow size using impregnated 3K, 6K, and 12K CF with a fixed active heated length (10 cm. Fig. 2b show that all tow sizes exhibited increasing steady-state temperature with increasing measured electrical power, although the temperature-power response varied among the different tow sizes. The datasets are represented using the same reduced heat-balance framework with tow-specific effective coefficients. Because the heated length is fixed, end/contact losses and other length-independent effects are incorporated into the fitted effective conductance. The resulting tow-size dependence therefore reflects the combined influence of fiber count, electrical resistance, resin loading, effective surface area, heat spreading, and heat dissipation during Joule heating. These results show that tow size is an important processing variable when defining electrical input and temperature windows for FLASH.

Direct comparison between dry and impregnated 12K CF further shows that resin impregnation alters the relationship between electrical input and steady-state temperature (Fig. 2c). Both conditions are predicted using the same reduced steady-state heat-balance model with condition-specific effective coefficients. For the dry condition, the fitted fourth-power coefficient converged effectively to the nonnegative lower bound, whereas the impregnated condition exhibited a finite radiation-like contribution. These fitted coefficients should not be interpreted as direct measurements of individual heat-transfer mechanisms. Rather, resin addition changes the aggregate electrothermal response through combined effects of resin loading, thermal mass, fiber-to-fiber contact, thermal coupling, resin distribution, and evolving resin state. Cure-related heat release may also contribute to the measured response; however, the steady-state temperature-power data do not independently isolate reaction heat, and no separate exothermic reaction term was included in the model. Complementary transient measurements further illustrate this change in electrothermal behavior (Supplementary Fig. 7). Across the tested electrical-input conditions, dry and impregnated CF exhibited distinct heating and cooling trajectories, with the impregnated CF generally reaching higher transient temperatures than the dry CF. Because the measured average electrical power differed between the two conditions, these trajectories are interpreted as comparative electrothermal responses rather than as an isolated material-property or cure-exotherm measurement. Together with the steady-state results, these observations demonstrate that impregnation measurably alters the thermal response of Joule-heated CF and must therefore be considered when defining curing process windows.

To further quantify the transient response, we evaluate the apparent average temperature-rise rate as a function of target temperature for dry and impregnated 12K CF (Fig. 2d). The two conditions exhibit distinct temperature-dependent trends, indicating that the presence of resin modifies the transient heating behavior of the fiber-resin system. These differences are consistent with changes in thermal mass, heat transfer, fiber contact, resin distribution, and possible cure-related heat contribution. Because electrical power can vary during direct Joule heating, this apparent average temperature-rise rate is treated as a process-response metric rather than as an intrinsic cure-kinetics parameter. The inset shows the same data in an Arrhenius relationship between ln(rate) and inverse absolute temperature (1/T).

To connect the thermal response to practical processing conditions, the characteristic curing time is estimated as a function of temperature (Fig. 2e). The estimated curing time decreases obviously with increasing processing temperature, consistent with thermally activated epoxy curing. This trend is well fitted by an Arrhenius-type relationship between temperature and cure time (with the manufacturer-guided reference cure condition included, see details in Methods). This temperature-time relationship provides a practical processing guide, and it is not a direct measurement of intrinsic isothermal cure kinetics. Based on this relationship, proper FLASH temperature setpoints and dwell durations can be selected, such as the 120 °C, 128 s condition used in subsequent curing experiments.

To understand the influence of different processing conditions selected from the above relationship, fabricated composites are evaluated using thermogravimetric analysis (TGA) and differential scanning calorimetry (DSC). TGA shows that all specimens have decent thermal stability below 200 °C (with a recommended service temperature of about 150 °C), and major mass loss occur between approximately 330 and 430 °C, followed by gradual mass loss at higher temperatures. The terminal residual mass fractions varies between 48.3 to 68.9 wt% among samples fabricated with different tow sizes and curing temperatures (Fig. 2f), which is mainly contributed to the differences in fiber-to-resin composition rather than the processing condition. Yet, it is noticed that without the standard low-temperature curing (recommended by the epoxy manufacturer), fast high-temperature curing at 120 °C may not result in the best thermal stability (reflected in the weight change slop in the inset of Fig. 2f). Moderate curing temperature at 100 °C gives better thermal stability than both 80 and 120 °C. By examing with DSC, it is found that all Joule-cured specimens exhibitminimal residual exotherm relative to uncured epoxy, regardless of the processing temperature within the selected window (Fig. 2g) and number of CF tow (Fig. 2h), demonstrating sufficient high degree of cure (DoC) above 99.9%. This confims that FLASH is suitable for manufacturing CF-reinforced high-temperature epoxy composites.

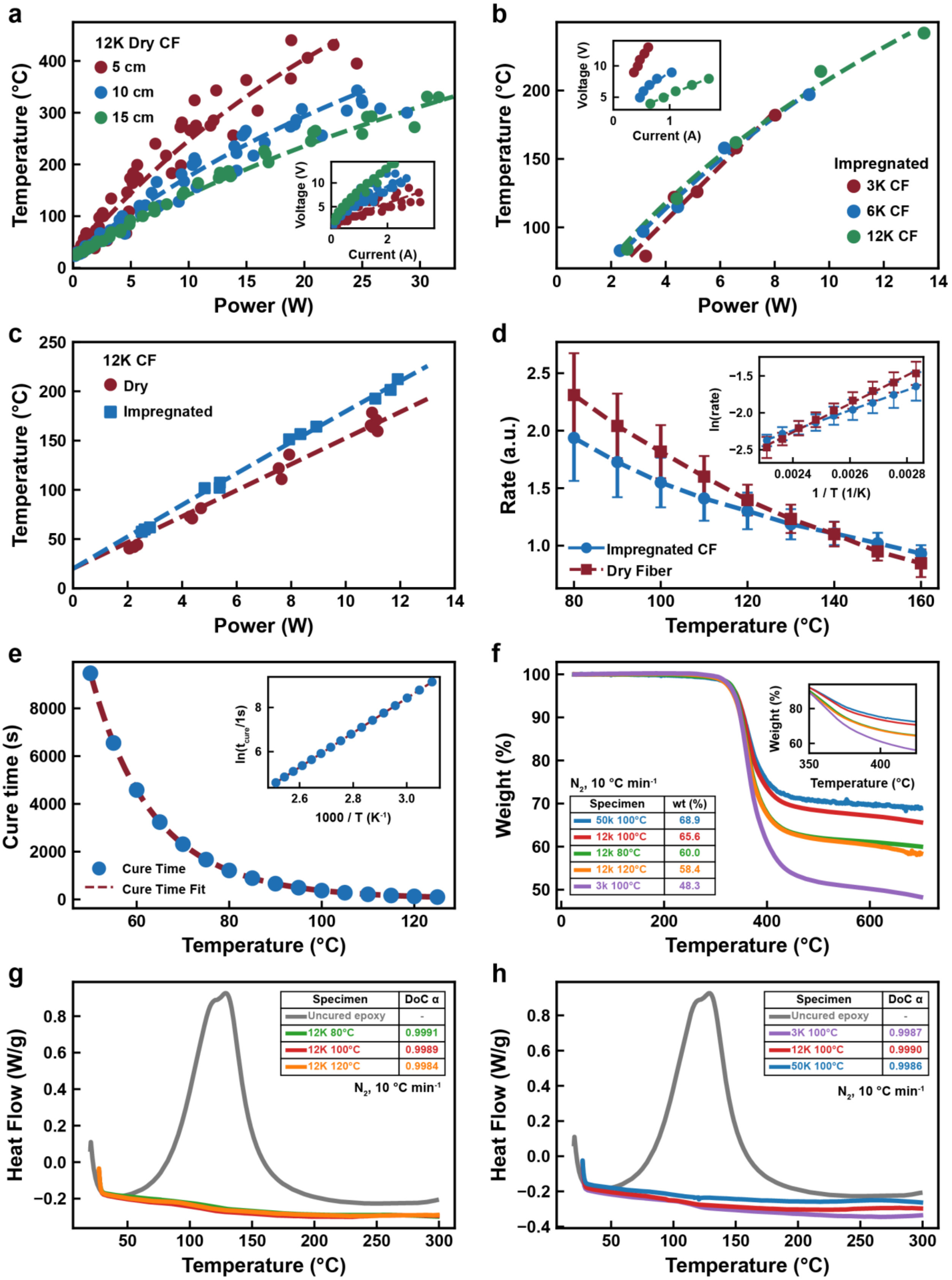

| Specimen | wt (%) |
| --- | --- |
| 50k 100°C | 68.9 |
| 12k 100°C | 65.6 |
| 12k 80°C | 60.0 |
| 12k 120°C | 58.4 |
| 3k 100°C | 48.3 |

| Specimen | DoC α |
| --- | --- |
| Uncured epoxy | - |
| 12K 80°C | 0.9991 |
| 12K 100°C | 0.9989 |
| 12K 120°C | 0.9984 |

| Specimen | DoC α |
| --- | --- |
| Uncured epoxy | - |
| 3K 100°C | 0.9987 |
| 12K 100°C | 0.9990 |
| 50K 100°C | 0.9986 |

**Fig. 2 | Electrothermal response and their influence on cured composites. a,** Steady-state temperature as a function of power for dry 12K CF tows. Dashed curves show reduced heat-balance fits accounting for length-dependent heat loss, length-independent end/contact losses, and nonlinear radiative loss. The inset shows the corresponding current-voltage behavior. **b,** Steady-state temperature as a function of power for impregnated CF tows. Dashed curves show tow-specific reduced heat-balance fits. The inset shows the corresponding current-voltage behavior. **c,** Temperature of dry and impregnated 12K CF under different Joule heating power. **d,** Apparent heating-rate response as a function of temperature during direct Joule heating. The inset shows an Arrhenius-type representation, plotted as ln(rate) versus 1/T. **e,** Temperature dependence of characteristic curing time, represented using an Arrhenius-informed fit. The inset shows the corresponding linear format of Arrhenius relationship. **f,** Thermogravimetric analysis (TGA) curves of Joule-cured composite samples, with the inset and table summarizing residual weight fraction (namely, CF wt%). Differential scanning calorimetry (DSC) thermograms comparing uncured epoxy with samples cured at different temperatures (**g**) and different two sizes at 100 °C (**h**). Inset table shows the corresponding calculated degree of cure (DoC, α). Specimens prepared for Fig. 2 g-h are cured at 80 °C for 1213 s, at 100 °C for 370 s, and at 120 °C for 128 s.

## Specific energy consumption and process scaling

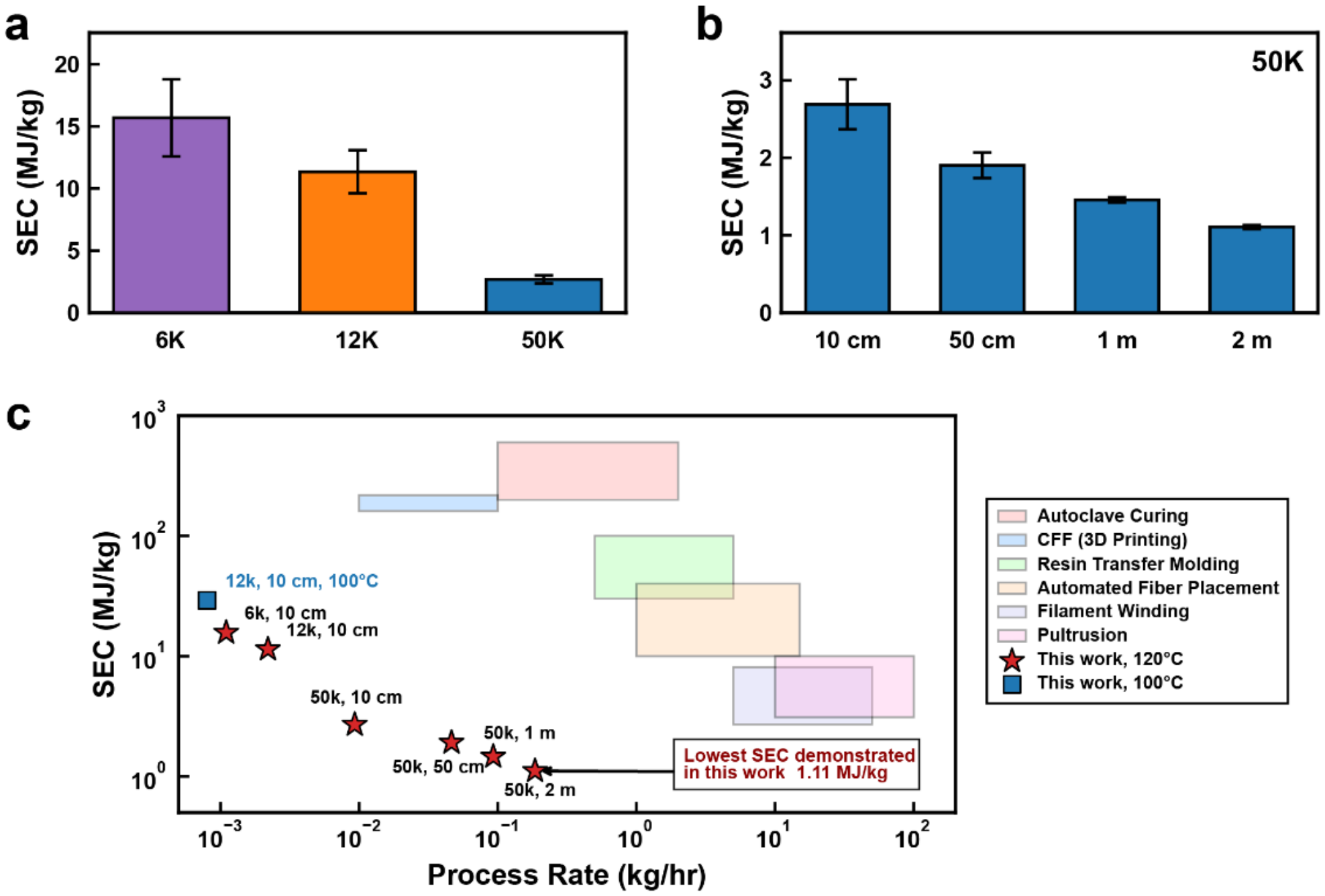

**Fig. 3 | Specific energy consumption (SEC) of FLASH. a,** SEC of Joule curing for composites fabricated with different CF tow sizes at a fixed active heated length of 10 cm (6K, n = 17; 12K, n = 14; 50K, n = 6). **b,** SEC of 50K CF composites at different active heated lengths (10 cm, n = 6; 50 cm, n = 9; 1 m, n = 7; 2 m, n = 6). Error bars represent ± 1 standard deviation. **c,** Comparison of the present Joule-heating process with representative composite-manufacturing and fiber-placement routes reported in the literature. SEC was calculated from measured electrical energy normalized by cured composite mass and converted to MJ $kg^{-1}$ for comparison.

A central motivation for localized Joule heating is to reduce the electrical energy required for curing by generating heat directly within the CF composite rather than heating a large surrounding volume. We therefore quantify the specific energy consumption (SEC) of FLASH as a function of tow size, processed length, and process rate (Fig. 3). SEC is calculated by integrating the measured electrical power over the curing duration and normalized by the mass of the cured composite, with values reported in MJ $kg^{-1}$.

To assess the effect of tow-size on the SEC, impregnated 6K, 12K, and 50K CF tows are cured at 120 °C for 128 s over a fixed length of 10 cm using closed-loop temperature control. Under these matched curing conditions, SEC decreases substantially with increasing tow size, from approximately 15.69 MJ $kg^{-1}$ for 6K CF and 11.41 MJ $kg^{-1}$ for 12K CF to 2.69 MJ $kg^{-1}$ for 50K CF (Fig. 3a). Because the curing temperature, duration, and active heated length are held constant, this decrease is consistent with larger tows increasing the mass of composite cured per heating event while reducing the relative contribution of fixed or weakly tow-dependent electrical and thermal losses. Increasing tow size therefore provides a potential route for improving the energy efficiency in localized Joule curing. A similar scaling trend is observed as the active heated length increases. For 50K CF, the SEC decreases from approximately 2.69 MJ $kg^{-1}$ at 10 cm to 1.91 MJ $kg^{-1}$ at 50 cm, 1.46 MJ $kg^{-1}$ at 1 m, and 1.11 MJ $kg^{-1}$ at 2 m (Fig. 3b). This monotonic decrease is consistent with startup, electrode/contact, and other fixed or weakly length-dependent losses being distributed over a greater mass of cured composites. Thus, SEC improves with increasing length across the tested range, reaching the lowest measured value for the 2 m-long 50K CF.

To compare the energy efficiency with representative composite manufacturing and fiber-placement routes reported in the literature, we plot all the SEC data in Fig. 3. Overall, FLASH conditions occupy a relatively low SEC region compared with the industry manufacturing approaches, particularly for larger tow sizes and longer processing lengths. The 12K CF, 10 cm condition processed at 100 °C for 370.2 s exhibited an SEC of approximately 29.07 MJ $kg^{-1}$, compared with approximately 11.41 MJ $kg^{-1}$ for the corresponding 120 °C condition processed for 128 s. The higher SEC at 100 °C is primarily associated with the longer dwell time required at the lower processing temperature, demonstrating a practical tradeoff between curing temperature, process duration, and total electrical energy input.

The lowest SEC measured in this study is approximately 1.11 MJ $kg^{-1}$ for the 2 m-long 50K CF condition. However, comparison with literature-reported manufacturing processes should be interpreted as a process-context benchmark rather than as a direct equivalence in overall manufacturing efficiency. Reported SEC values can depend strongly on system boundary, equipment scale, composite mass fraction, heating method, processing rate, cure schedule, and the inclusion or exclusion of auxiliary equipment energy. Likewise, the present SEC values quantify the measured electrical energy delivered during localized Joule curing and do not represent a full life-cycle or facility-level energy assessment.

Taken together, the energy performance of FLASH is strongly scale dependent considering the unnecessary energy waste caused by contact resistance. By increasing tow size and active heated length, the amount of composite material cured per heating event increases while the relative contribution of losses distributed over a bigger mass, leading to a lower SEC value. Within the conditions investigated here, localized Joule curing exhibits a significantly lower SEC compared with the mature industrial composite manufacturing approaches, providing an important basis for extending FLASH from laboratory-scale specimens toward larger continuous-fiber structures.

## From FLASH to lightweight applications

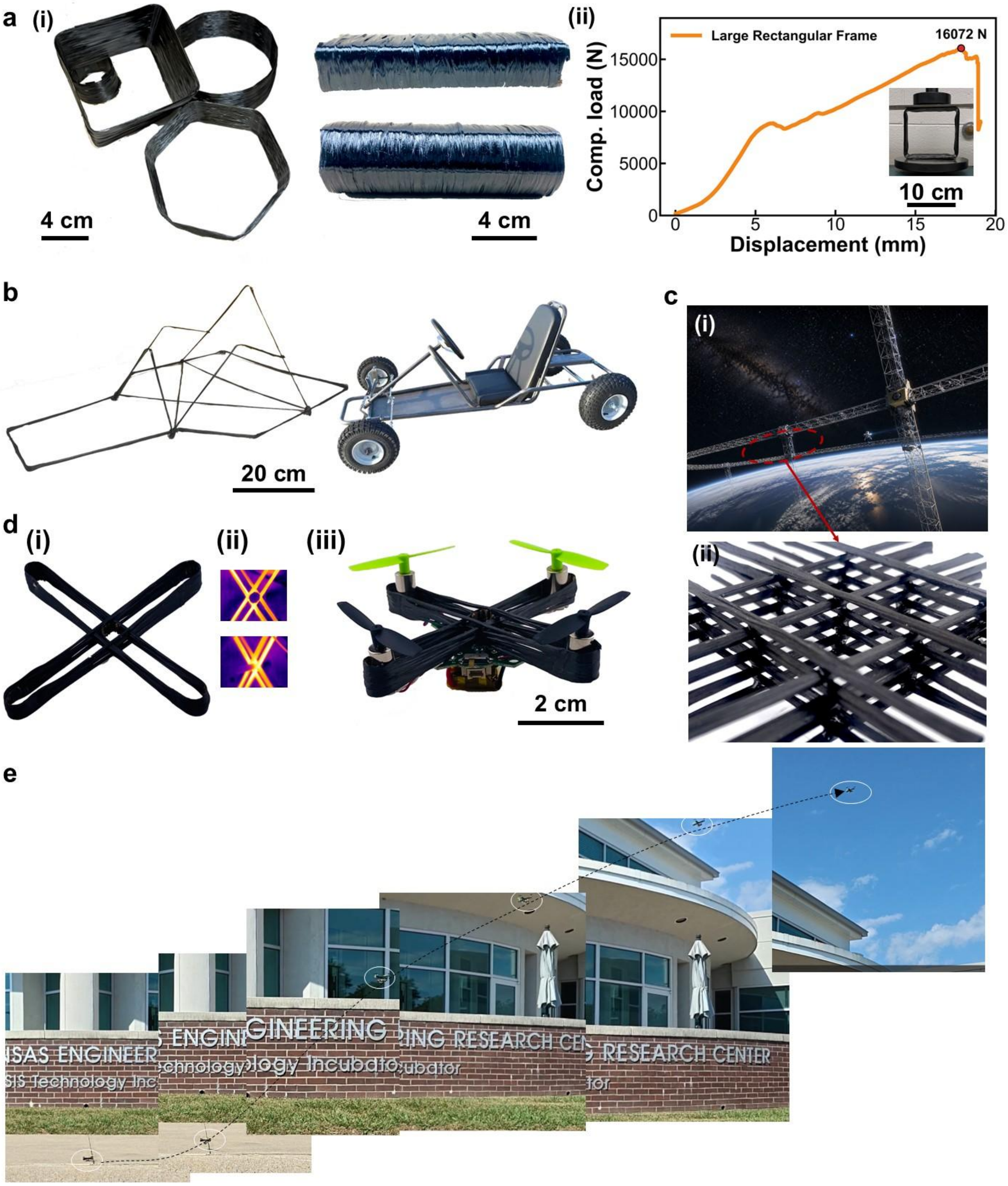

**Fig. 4 | FLASH-enabled lightweight applications. a,** Composite shell, and tube: (i) Representative square, circular, and hexagonal shell structures and cylindrical composite members. (ii) Compression load-displacement response of a large rectangular frame, demonstrating load-bearing capability of the fabricated composite architecture. **b,** Larger vehicle-inspired frame-like composite structure. **c,** Conceptual illustration of architectured composite construction for space applications (i), and a representative lattice-like structure (ii). **d,** Functional quadrotor frame: (i) The fabricated composite frame, (ii) infrared images during curing, and (iii)

integrated drone. **e,** Snapshots of drone flight trajectory at Univeristy of Arkansas Engineering Research Center.

Lastly, we evaluate whether FLASH could be extended from fiber-level processing to structurally relevant continuous CF composite geometries. Figure 4a(i) shows representative shell, and tube structures fabricated through repeated placement and in-situ Joule curing, including polygonal shells and cylindrical composite members. These demonstrations show that FLASH can extend beyond single-path structures toward architectures with larger cross-sectional features and repeated reinforcement placement.

To examine the load-bearing capability of a representative FLASH-fabricated architecture, a large rectangular composite frame is tested under compression (Fig. 4a(ii)). The specimen, with a mass of 94.72 g, sustained a peak compressive load of approximately 16,072 N before abrupt structural failure. A representative rectangular hollow composite shell was also evaluated separately and sustained a peak compressive load of 3976.5 N with a mass of 21.08 g, corresponding to a mass-normalized peak load of 188.6 N $g^{-1}$ (Supplementary Table 5). Because these measurements are performed on proof-of-concept structural geometries rather than standardized material coupons, the results are interpreted as demonstrations of architectural load-bearing capability rather than as intrinsic material-property measurements.

The fabrication strategy is also demonstrated for a vehicle-frame-like structure (Fig. 4b), indicating the potential applications in automotive structure and personel aerial vehicles. It should be noted that this vehicle-inspired geometry is presented as a manufacturing concept rather than an application-ready structural component. It demonstrates that the process can be extended to produce larger frameworks that combine continuous reinforcement, low structural mass, and geometric adaptability. Furthermore, we envision FLASH for space construction (Fig. 4c). As an example, a lattice-like CF architecture is fabricated through localized curing and additive joining. This approach can support on-site construction and repair of lightweight trusses while reducing the need to transport bulky prefabricated structures and specialized equipment. In environments where transported mass, tooling, and available processing energy are constrained, such as off-Earth construction, localized energy delivery may offer a useful manufacturing strategy.

As a functional proof of concept, a quadrotor frame is fabricated using FLASH and integrated into an assembled drone platform (Fig. 4d). The composite frame has a mass of 1.80 g compared with 2.15 g for the reference plastic frame, reducing the corresponding all-up mass from 13.15 g to 12.80 g. Assuming unchanged propulsion performance, this mass reduction corresponds to a calculated 2.7% increase in relative thrust-to-weight ratio. Infrared (IR) images (Fig. 4d-ii) of the crossover region further confirms localized heating at an electrically connected structural junction during fabrication. Afterwards, the assembled drone is set to fly (Fig. 4e), showing decent performance. This result indicates that our FLASH can enable practical functional applications.

## Conclusions

In summary, we have reported FLASH, a continuous carbon fiber-enabled localized Joule heating and tension-driven structuring strategy for manufacturing thermoset composites. FLASH enables in-situ curing of impregnated continuous CF while reducing reliance on part-specific molds and bulk thermal curing infrastructure. The process can be controlled by adjusting applied electrical power, and tuning heated length, and tow size. This approach also shows appealing specific energy consumption, compared with industry composite manufacturing approaches. Demonstrations of various structures suggest that our approach may compensate existing composite manufacturing methods, create complex 3D composites, and open new applications in transporation, automotive, and aerospace. Yet, further work is required to improve resin impregnation, precise fiber placement and tension control, consolidation, heating uniformity, and structural reproducibility. Integrating closed-loop sensing with robotic manipulation can advance FLASH toward the automated manufacturing of larger, lightweight, geometrically adaptable composites.

# Methods

Continuous CF tows were used as both structural reinforcement and electrically conductive heating elements. The investigated tow sizes were 3K T300B (T300B 3000-40B, Toray Composite Materials America, Inc.), 6K HexTow AS4C (Hexcel), 12K HexTow AS4C (Hexcel), and 50K ZOLTEK Px35 (Zoltek Corporation). The primary thermoset system used in this study was FibreGlast System 4600 High Temperature Infusion Epoxy Resin with System 4690 hardener. Resin and hardener were mixed at a 5:1 mass ratio according to the manufacturer recommendation.

## Resin preparation, fiber impregnation, and structural fabrication

The epoxy resin and hardener were mixed at a 5:1 mass ratio and degassed under vacuum for 10 min at approximately -30 inHg before use. For impregnated CF experiments**,** continuous CF tow was passed through a tapered-tip syringe filled with mixed resin to provide in-line impregnation before placement. Tapered tips with nominal outlet diameters of approximately 1.0, 1.1, 1.25, and 1.6 mm were selected according to tow size. Tip diameter was adjusted empirically to provide adequate resin infiltration while minimizing uncontrolled resin flow from the outlet. The impregnated tow was pulled through the syringe at an estimated speed of approximately 25–50 mm $s^{-1}$.

After impregnation, the tow was positioned using engineered contact points and manually applied tension to produce the intended geometry. Tension was not independently measured; it was applied to maintain a taut, approximately horizontal fiber span during straight-span tests and to retain the intended geometry during structural fabrication. Resin-to-fiber ratio was not measured during impregnation. Final composite composition was instead evaluated through thermogravimetric analysis.

Planar, out-of-plane, multi-pass, shell-like, tube-like, and frame-like structures were fabricated through sequential placement of continuous tow followed by localized Joule curing. For selected wound and 2.5D geometries, including the structures shown in Fig. 1d and 4a, a motorized rotary fixture (IKIER R1) was used during deposition and curing.

## Direct-current thermal-response platform and midpoint temperature measurement

The steady-state thermal-response experiments in Fig. 2a–c were conducted using direct-current electrical excitation without pulse-width modulation, MOSFET switching, or closed-loop temperature control. The direct-current experimental platform is summarized in Supplementary Table 1, with a representative overall system photograph shown in Supplementary Fig. 3 and the electrical-contact and midpoint-temperature measurement configuration shown in Supplementary Fig. 8. A TekPower TP1803D direct-current power supply was connected to the continuous CF tow through flat toothless copper clips positioned at the tow ends. The clip-to-clip spacing defined the active heated length. Active heated lengths of 5, 10, and 15 cm were examined for dry 12K CF in Fig. 2a. The tow-size comparison and dry-versus-impregnated comparison in Fig. 2b and 2c used a 10 cm active heated span.

Temperature was measured using an NTC100 thermistor held in direct contact with the midpoint of the active heated span by a fixture (Supplementary Fig. 8). Light contact pressure from the fixture, together with tow tension, maintained sensor contact with the fiber. No adhesive, thermal paste, or insulation was used at the sensor-contact location. The recorded temperature therefore represents a local midpoint contact temperature of the Joule-heated tow rather than a spatially averaged or internal temperature of the complete composite structure. For each electrical condition, the steady-state temperature was defined as the final plateau temperature after the applied power had been maintained for several minutes and the measured temperature no longer showed a sustained increase. Measured electrical input power was calculated from the power-supply voltage and current readings as

$$P_{elec} = V\ I$$

where $V$ and $I$ are the recorded supply voltage and current, respectively. Because the voltage and current were obtained from the power supply, $P_{elec}$ represents the measured electrical input to the clip–tow curing circuit.

As a complementary transient experiment, dry and impregnated 12K CF tows were compared under direct-current Joule heating (Supplementary Fig. 7). Separate dry-CF and impregnated-CF runs were performed using a 10 cm active heated span, while temperature was monitored continuously over time using the thermistor-based contact measurement approach described above. Four electrical-input conditions were examined, corresponding to average heating powers of approximately 2.01 and 2.47 W, 4.08 and 4.91 W, 7.29 and 7.95 W, and 10.60 and 11.01 W for the dry-CF and impregnated-CF conditions, respectively. For each condition, temperature was recorded during both heating and subsequent cooling after power removal to compare the transient electrothermal responses of the two material states.

## Infrared imaging and hardware-in-the-loop fabrication control

An MLX90640 infrared array sensor (Adafruit, 32 × 24 pixels) mounted on a Raspberry Pi 4 Model B was used for spatial thermal visualization during Joule-heated fabrication. This infrared platform was used for the representative localized-heating observations and fabrication demonstrations in Fig. 1 and 4. The infrared imaging platform is summarized in Supplementary Table 1, and representative hardware configurations are shown in Supplementary Fig. 9. The MLX90640 measurements were cross-checked against a FLIR ETS320 infrared camera, and distance- and value-based corrections were applied within the fabrication workflow.

Thermal frames were acquired through an $I^2C$ interface at a nominal refresh rate of 8 Hz. For each valid frame, the maximum valid apparent surface temperature within the camera field of view was identified. Frames containing implausible pixels or isolated high-temperature spikes were rejected, and a three-frame median filter was applied to suppress transient artifacts. The filtered maximum apparent temperature was transmitted from the Raspberry Pi to MATLAB through a TCP/IP connection. This signal represents a filtered maximum apparent surface temperature within the infrared field of view and was not used as the primary quantitative temperature measurement for the steady-state thermal-response experiments in Fig. 2a–c.

For selected fabrication demonstrations, the infrared feedback signal was used in a MATLAB/Simulink hardware-in-the-loop control architecture. The filtered infrared temperature was compared with a prescribed setpoint in a PID controller, and the controller output was converted to a 0–100% duty-cycle command. MATLAB transmitted the duty-cycle command to an Arduino Mega 2560, which generated a PWM signal on digital pin D9. The PWM signal drove an FQP30N06L N-channel MOSFET switching circuit that regulated electrical power delivered to the CF tow. PID gains were empirically tuned for the relevant tow size, active heated length, and fabrication geometry. The complete infrared-feedback measurement and control architecture is shown in Supplementary Fig. 9.

## Closed-loop thermistor-controlled curing and energy-measurement platform

The temperature-controlled experiments associated with Fig. 2d–h and the specific-energy-consumption experiments in Fig. 3 used an Arduino Mega 2560 for closed-loop thermal control. A contact-based NTC thermistor was positioned at the midpoint of the active heated span using the fixture-based contact approach described under “Direct-current thermal-response platform and midpoint temperature measurement.” The measured local tow temperature was used as feedback for a PID controller implemented on the Arduino. The controller generated a pulse-width-modulation command on digital pin D9, which drove an FQP30N06L N-channel MOSFET switching circuit to regulate electrical power supplied to the CF tow. The closed-loop thermistor-based curing configuration is summarized in Supplementary Table 1, and a representative midpoint thermistor-contact configuration is shown in Supplementary Fig. 8.

The control firmware converted the thermistor signal using sensor-specific resistance-temperature parameters configured for the thermistor used in each experiment. Thermistor readings were averaged across multiple analog-to-digital-converter samples before each control update. PID control was updated at 100 ms intervals, and serial telemetry was output at 500 ms intervals. PID gains were tuned for the relevant tow size, active heated length, and target-temperature condition using a relay-autotuning routine followed by experimental adjustment as needed.

A Kiprim DC310S power supply was used for the closed-loop temperature-control experiments and the centimeter-scale specific-energy-consumption experiments. Electrical voltage, current, and power were measured using Adafruit INA219 or INA238 sensing modules, depending on the experimental configuration, and transmitted through the Arduino serial interface to a Python-based logger. For meter-scale energy experiments, a Diaiary BPS1203 power supply was used. Electrical energy was calculated from the time-resolved voltage-current measurements as described under “Specific energy consumption analysis.”

The closed-loop platform was used to reach prescribed curing temperatures and to record controlled thermal and electrical responses. It was distinct from the direct-current, uncontrolled steady-state measurements used for Fig. 2a–c**.**

## Reduced-order steady-state heat-balance model and parameter fitting

The steady-state temperature–power responses in Fig. 2a–c were represented using reduced-order heat-balance models accounting for effective linear heat loss, end/contact losses, and a nonlinear radiation-like contribution. Separate formulations were applied to the heated-length, tow-size, and dry-versus-impregnated comparisons. Model parameters were estimated using constrained nonlinear least-squares fitting in Python, and fitted coefficients and goodness-of-fit statistics are reported in Supplementary Table 2. Full model equations, parameter definitions, numerical scaling, weighting procedures, and fitting details are provided in Supplementary Note 1.

## Apparent average temperature-rise-rate analysis

The transient response of dry and impregnated 12K CF was evaluated using an apparent average temperature-rise rate. For each target temperature, the rate was calculated from the initial ambient temperature and the elapsed time required for the sample to reach the prescribed target temperature:

$$\beta_{app} = \frac{T_{target} - T_0}{t_{target}}$$

where $T_{target}$ is the prescribed target temperature, $\mathrm{T}_0 = 25\ ^\circ\mathrm{C}$ is the initial temperature, and $t_{target}$ is the measured time required to reach the target temperature. This metric represents the average temperature rise from the initial condition to the target condition; it is not an instantaneous $dT/d\mathrm{t}$ measurement and was not interpreted as an isolated cure-kinetics parameter.

For each target temperature, the uncertainty in the apparent average temperature-rise rate was estimated by first-order propagation of the standard deviation in target-reaching time:

$$\sigma_{\beta} \approx \beta_{app} \left( \frac{\sigma_t}{\bar{t}_{target}} \right)$$

where $\sigma_t$ is the standard deviation of target-reaching time and $\bar{t}_{target}$ is the mean target-reaching time. The resulting apparent average temperature-rise rates were plotted as a function of target temperature for dry and impregnated 12K CF in Fig. 2d.

## Characteristic curing-time estimation

Characteristic curing time was estimated to provide practical temperature-time guidance for closed-loop Joule curing of the FibreGlast System 4600 epoxy. The manufacturer-recommended room-temperature cure schedule, approximately 24 h near ambient temperature, was used as the initial process reference. This reference condition was translated to elevated processing temperatures using an Arrhenius-based process-time relationship:

$$t_{cure}(T) = t_{ref} exp \left[ \left( \frac{E_{a,eff}}{R} \right) \left( \frac{1}{T} - \frac{1}{T_{ref}} \right) \right]$$

where $t_{cure}(T)$ is the estimated characteristic curing time at processing temperature $T$, $t_{ref}$ is the manufacturer-guided reference curing time at $T_{ref}$, $R$ is the universal gas constant, and $E_{a,eff}$ is an effective process activation-energy parameter. All temperatures were expressed in Kelvin (K). An effective activation-energy value of $66.83\ kJ\ mol^{-1}$ was used to generate the temperature-time guidance shown in Fig. 2e. This value was selected to represent the practical Joule-curing workflow, including heating the composite from room temperature to the prescribed setpoint followed by a controlled dwell period. Accordingly, the elevated-temperature conditions shown in Fig. 2e, including the 120 °C, 128 s condition, were derived process-time estimates rather than reference curing conditions.

The resulting relationship was used as a practical guide for selecting closed-loop Joule-curing setpoints and dwell durations. The selected conditions were subsequently assessed using thermogravimetric analysis to evaluate residual mass behavior and differential scanning calorimetry to evaluate residual exotherm and calculated degree of cure. The relationship was not interpreted as a direct measurement of intrinsic isothermal epoxy cure kinetics or activation energy.

For visualization, the process-time relationship was expressed in linearized Arrhenius form as

$$ln\left(\frac{t_{cure}}{s}\right) = C + \left(\frac{E_{a,eff}}{1000R}\right)\left(\frac{1000}{T}\right)$$

where $C$ is an intercept determined by the selected reference curing condition. This representation is shown in the inset of Fig. 2e.

## Specific energy consumption analysis

Electrical energy input during Joule curing was calculated by time-integrating the measured electrical power, and specific energy consumption (SEC) was obtained by normalizing the electrical energy by the mass of the cured composite specimen. For the tow-size comparison, impregnated 6K, 12K, and 50K CF tows were cured at 120 °C for 128 s over a fixed 10 cm active heated length. The 12K CF, 10 cm condition shown in Fig. 3c was additionally processed at 100 °C for 370.2 s. For the length-scaling study, 50K CF was processed at 120 °C for 128 s over active heated lengths of 10 cm, 50 cm, 1 m, and 2 m. Replicate counts, mean SEC values, and standard deviations are reported in Fig. 3 and Supplementary Table 3. Full energy-integration equations, calculation procedures, and measurement details are provided in Supplementary Note 2.

## Differential scanning calorimetry and thermogravimetric analysis

Differential scanning calorimetry (DSC) was performed using a Discovery DSC 2500 instrument (TA Instruments) to evaluate residual curing behavior of Joule-cured composite specimens and uncured FibreGlast System 4600 epoxy. Samples were equilibrated near 27 °C and heated to 350 °C at 10 °C $min^{-1}$ under nitrogen. The total reaction enthalpy of the uncured epoxy was determined as 331.08 J $g^{-1}$. Because the cured specimens contained both CF and epoxy matrix, residual curing enthalpy was normalized by the TGA-estimated epoxy mass fraction before calculation of degree of cure. Thermogravimetric analysis (TGA) was performed using a Discovery TGA 5500 instrument (TA Instruments), with samples heated to 700 °C at 10 °C $min^{-1}$ under nitrogen. Terminal residual mass fraction was used as a composition-related metric and as an approximate basis for estimating the epoxy mass fraction. Full DSC integration, resin-mass normalization, degree-of-cure calculations, and TGA analysis procedures are provided in Supplementary Note 3.

## Compression testing and quadrotor mass comparison

Compression testing was performed using an H50KT universal testing machine (Tinius Olsen) to evaluate representative FLASH-fabricated structural architectures. Peak compressive load was defined as the maximum recorded load before structural failure. Because the tested structures were proof-of-concept architectures rather than standardized material coupons, the measurements were interpreted as structural demonstrations rather than intrinsic material-property measurements. For the quadrotor demonstration, frame and assembled vehicle masses were measured using a laboratory balance, and the relative thrust-to-weight change was calculated assuming unchanged propulsion performance between configurations. Full specimen geometries, testing conditions, measured loads, mass measurements, and calculation procedures are provided in Supplementary Note 4, with summary results reported in Supplementary Tables 4 and 5.

### Statistical analysis and data handling

Data processing, model fitting, and figure generation were performed using Python with NumPy, pandas, SciPy, and Matplotlib. Unless otherwise stated, reported summary values are presented as mean ±1 standard deviation. For the specific-energy-consumption measurements in Fig. 3, error bars represent ±1 standard deviation across independent replicate curing runs; replicate counts are reported in the figure caption and Supplementary Table 3.

For the Fig. 2a–c steady-state thermal-response datasets, each plotted marker represents an individual steady-state temperature-power measurement. These observations were fitted directly and were not aggregated into matched replicate means at each electrical-input condition; therefore, uncertainty bars were not reported. Reduced-order heat-balance fits were evaluated in electrical-power space using the coefficient of determination, $R^2$, and root-mean-square error, RMSE. For the apparent average temperature-rise-rate analysis in Fig. 2d, uncertainty was estimated from variation in target-reaching time as described under “Apparent average temperature-rise-rate analysis.”

No formal inferential statistical comparisons were performed. The compression and quadrotor demonstrations were treated as proof-of-concept structural and functional measurements, with the tested specimen number and calculation basis stated directly in the corresponding Methods and Results sections.

## Data availability

The main data generated in this study are provided in the article and Supplementary Information. All data are available from the corresponding authors upon request.

## Acknowledgements

This work was supported by University of Arkansas through startup package to W.S. We would like to thank Mr. Mike Kyle for assistance in mechanical test. We also like to acknowledge CarbonForm Inc. for their insightful discussion.

## Author contributions

W.S. conceived and supervised the project; N.T. performed experments and analyzed the data; Y.L. helped in the sample fabrication and data collection; K.D. and K.F. helped in the composite characterization; N.T. and W.S. wrote the manuscript. All the authors discussed and contributed to the project.

**Competing interests**: W.S. and N. T. are listed as co-inventors on a US patent (No. 12636829) that covers the design and principle of the composite manufacturing.

**Correspondence and requests for materials** should be addressed to W.S.